# Parameter Sensitivity of an Ultra-Low-Resolution Climate Model

**B. Moose[1,2], I. Griniasty[3,4], A. G. Pendergrass[1], T. Eidhammer[5], M. L. Duffy[6,7]**

[1]Department of Earth and Atmospheric Sciences, Cornell University, Ithaca, NY, USA

[2]School of Meteorology, University of Oklahoma, Norman, OK, USA

[3]School of Mechanical Engineering, Tel Aviv University, Tel Aviv, Israel

[4]Center for Physics and Chemistry of Living Systems, Tel Aviv University, Tel Aviv, Israel

[5]NSF National Center for Atmospheric Research, Boulder, CO, USA

[6]Department of Atmospheric Sciences, University of Utah, Salt Lake City, UT, USA

[7]Department of Land, Air, and Water Resources, University of California, Davis, CA, USA

Corresponding author: Angeline G. Pendergrass (a.pendergrass@cornell.edu)

## Key Points:

- A perturbed-parameter ensemble of the Community Atmosphere Model (CAM6.3) is run at ultra-low (10x15) and standard (1 degree) resolutions
- The ultra-low-resolution and standard-resolution configurations respond similarly to parameter changes
- These similarities in behavior indicate that ultra-low-resolution runs can provide a cost-efficient way to explore model parameter space

## Abstract

The high computational cost of climate model simulations presents a challenge for exploring model response to parameter changes. Here, we investigate the impact of substantially reducing model resolution – one approach to lowering costs – on the behavior of a perturbed parameter ensemble (PPE). We compare output and parameter sensitivities from current standard-resolution (nominal 1°) and inexpensive, ultra-low-resolution (10° x 15°) configurations of an existing Community Atmosphere Model version 6.3 PPE. PPE output shows some differences between resolutions, but similarities in large-scale output patterns suggest that ultra-low-resolution runs reproduce fundamental aspects of the climate. We find strong similarities in the global-mean response of PPE output to parameter changes between resolutions, while agreement in spatial response patterns varies for different parameters and variables. Parallels between parameter sensitivity in the ultra-low-resolution and standard-resolution ensembles suggest that extracting useful information from low-cost, ultra-low-resolution PPEs is feasible.

## Plain Language Summary

Climate models include many uncertain or unmeasurable parameters. Many of these parameters are settings or thresholds used in a model’s simplified representation of processes such as turbulence or cloud microphysics. Collections of climate model runs performed with different parameter values, called perturbed parameter ensembles, are one way to understand how models respond to variations in parameters. This information helps specify better parameter values and assign uncertainties to climate projections. Running these ensembles at current standard spatial resolutions is computationally expensive; reducing model resolution allows for more model runs. In this study, we test whether cheaper, ultra-low-resolution simulations behave similarly to standard resolution simulations, to determine if they might be useful. To do this, we compare output from two perturbed parameter ensembles, one at standard resolution and the other at ultra-low resolution but otherwise identical. We find that, in a global-mean sense, simulations at both resolutions respond similarly to parameter changes, and fundamental aspects of the climate system are reproduced at ultra-low-resolution. Since the effects of parameters in the ultra-low-resolution runs closely resemble the corresponding effects in standard-resolution runs, learning valuable information about model parameter sensitivity from a large, cheap, ultra-low-resolution ensemble is likely possible.

## 1. Introduction

Climate models often handle complex or subgrid-scale processes using simplified representations which depend on parameter values (Hourdin et al., 2017; Mignot et al., 2021). Adjustment of these parameter values within reasonable ranges can substantially affect model behavior. For example, parameter changes can greatly impact climate sensitivity (e.g., Duffy et al., 2024; Murphy et al., 2004; Peatier et al., 2022; Sanderson, 2011) and regional precipitation response to $CO_2$ doubling (Neelin et al., 2010), information crucial for predicting future climate impacts.

Knowledge of how model behavior varies in response to parameter changes is valuable. The current process of selecting optimal model parameter sets (i.e., those that produce output matching observations), known as model tuning, can be largely manual and subjective (Hourdin et al., 2017). This has sparked interest in automatic tuning algorithms (e.g., Bonnet et al., 2025; Qian et al., 2018), which require information about model parameter sensitivity for training. Further, Murphy et al. (2004) and Regayre et al. (2023) use parameter sensitivity information to help constrain climate measures. Optimization techniques, along with knowledge of parameter sensitivity, can also help create refined ensembles with more diverse (Peatier et al., 2022) or more realistic (Elsaesser et al., 2025; Sexton et al., 2021) output. All of these efforts contend with the challenge of exploring a high-dimensional model parameter space in which different parameter combinations could produce equally-accurate output (Lee et al., 2016; Mauritsen et al., 2012; Williamson et al., 2013) and in which output may depend nonlinearly on parameters (Chen et al., 2025; Neelin et al., 2010; Qian et al., 2018; Zhang et al., 2023).

Estimates of models’ parametric sensitivities are often obtained from perturbed parameter ensembles (PPEs), which are collections of climate model runs in which parameter values are varied. In PPE studies, each perturbed parameter is assigned a reasonable range or prior distribution from which specific values are sampled (e.g., Eidhammer et al., 2024; Sexton et al., 2019). While sampling many thousands of parameter sets within PPEs would be useful, computational cost limitations make large PPEs (above $O(10^2)$-$O(10^3)$ members) of typical-resolution, multi-year model runs infeasible (Sexton et al., 2021; Williamson et al., 2012).

To explore high-dimensional parameter spaces under computational resource constraints, past work has used PPEs to train emulators which predict model output for unsampled parameter sets (e.g., Eidhammer et al., 2024; Neelin et al., 2010; Sanderson et al., 2008; Sexton et al., 2021). Some studies use emulators to predict low-dimensional summary measures such as global means (e.g., Bonnet et al., 2025; Karmalkar et al., 2019) and others emulate full output fields (e.g., Fletcher et al., 2022; Neelin et al., 2010). Prior work has shown good prediction accuracies using quadratic models (Bracco et al., 2013; Neelin et al., 2010), Gaussian process emulators (Eidhammer et al., 2024; Karmalkar et al., 2019), and convolutional neural networks (Fletcher et al., 2022), which suggests a degree of smoothness or predictability of model behavior (Bernstein & Neelin, 2016). Among other efforts to increase PPE size, some studies run large PPEs themselves composed of short-duration ensembles (Qian et al., 2018; Sexton et al., 2019). This strategy is based on findings suggesting similar parameter sensitivities between multi-year runs and 3-to-5-day ensembles (Qian et al., 2018; Sexton et al., 2019). Others consider a different approach, running low-cost low-resolution PPE members alongside a few typical-resolution members to efficiently train emulators (Anderson & Lucas, 2018; Fletcher et al., 2022; Williamson et al., 2012).

Sufficiently cheap model runs could permit running and analyzing a very large PPE directly instead of training emulators. Thoroughly exploring model behavior may require testing extreme parameter values and estimating derivatives of model output with respect to parameters. Direct model output from a very large PPE – as opposed to emulated output – may be more effective for these use cases. Further, physical consistency is enforced within and between direct model output fields, unlike emulated fields.

A large-PPE approach could prove useful if cheap, lower-resolution model runs behave similarly to expensive, higher-resolution runs. Here, we explore the extent to which model behavior is preserved upon substantially reducing model resolution. We re-run an existing 263-member Community Atmosphere Model Version 6.3 (CAM6.3) PPE documented by Eidhammer et al. (2024) at an ultra-low resolution (10° x 15° x 32 vertical levels, denoted ULR), a large reduction from the original PPE’s standard resolution (0.9° x 1.25° x 32 vertical levels, denoted SR) which decreases run costs by two orders of magnitude. In Section 3, we compare the behavior of the SR PPE to its ULR counterpart. We note parallels between ensembles which indicate that the cheap ULR runs could provide information about the behavior of the expensive SR model. Our findings suggest the potential for more comprehensive, lower-cost explorations of climate models’ parameter sensitivity, which we discuss in Sections 4 and 5.

## 2. Data and Methods

### *2.1. CAM6.3 PPE*

CAM6.3 is a version of the atmosphere component of the Community Earth System Model version 2 (Danabasoglu et al., 2020). The existing CAM6.3 PPE includes 263 members with 45 perturbed parameters, with one member excluded due to unstable runs (Duffy et al., 2024; Eidhammer et al., 2024). Parameters that are perturbed and their expert-elicited parameter ranges are listed in Table S1. Parameter sets are selected via uniform Latin hypercube sampling within these ranges (Eidhammer et al., 2024). Although tuned values of a few CAM6 parameters are known to depend on model resolution (Duffy et al., 2024; Keeble et al., 2021), the released ULR configuration has not gone through the scientific validation process in which tuned parameter values would be identified. Thus, we use identical parameter sets for the ULR and SR ensembles, including for their control members, which should suffice for comparing their parameter sensitivities.

We perform three-year runs of the ULR CAM6.3 PPE for present-day (PD) and uniform 4K sea surface temperature increase (SST4K) scenarios following Eidhammer et al. (2024). The PD scenario uses prescribed 1995-2005 mean greenhouse gas and aerosol emissions and 1995-2010 mean monthly SSTs (Eidhammer et al., 2024). The SST4K scenario is identical except for a 4K increase in prescribed SSTs (Eidhammer et al., 2024). Output from these two scenarios enables estimation of feedback components via kernel methods (e.g., Pendergrass et al., 2018; Zelinka et al., 2012; Duffy et al., 2024), and we use radiative feedback kernels from Pendergrass et al. (2018) herein. Kernels are conservatively regridded to the ultra-low-resolution grid before their application to ULR data. Besides feedbacks, all results use data from the PD ensembles alone. Further, all model output is temporally averaged across its three-year timespan to minimize the impact of short-term variability. In this work, generative AI tools (Claude, ChatGPT) were occasionally used to assist with coding and debugging, but in a limited manner.

ULR PPE runs were performed using the NSF National Center for Atmospheric Research (NSF NCAR) Derecho supercomputer (Computational and Information Systems Laboratory, 2023). A single-member 3-year run requires approximately 36 core-hours at ultra-low resolution, 200 times cheaper than standard resolution. Given the prohibitively large cost of rerunning the standard-resolution ensemble, SR PPE output from Eidhammer et al. (2024) was used without repeating the simulations. While the SR runs were performed on the since-retired NSF NCAR Cheyenne supercomputer, sensitivity tests using ULR runs suggest that the computing system discrepancy does not substantially impact spatially and temporally averaged model output. Further, temporal and global-mean output from 3-year runs captures the signal of parameter impacts well relative to internal variability (Fig. S1), indicating that the 3-year runs are sufficiently long for at least global mean analyses.

## *2.2. Analysis Framework*

We first compare the simulated climate between resolutions in Section 3.1 to determine whether CAM6.3 can adequately represent climate features at ultra-low resolution. We then evaluate the similarity of the ULR and SR models’ responses to parameter changes, which is the primary focus of this work, in Sections 3.2 and 3.3. In analyzing model output, we consider 20 single-level variables listed in Table S2. For some analyses, top-of-model net radiative flux (RESTOM, sign convention positive-down) is shown instead of its components (FSNT, FLNT) in

Table S2. While variables are selected subjectively, we aim to represent a broad set of climate measures and limit high correlations between selected variables.

## 3. Results

### *3.1. Overview of ultra-low-resolution and standard-resolution output*

We begin by comparing output from the SR and ULR configurations. The left two columns of Fig. 1 show output for four 2-D fields from the standard-resolution control member (at native standard resolution and conservatively regridded to ultra-low resolution). The third column shows the overall most similar ultra-low-resolution member according to a similarity metric we will discuss in Section 3.3. As tuned parameters may depend on resolution, we show the ULR member with most similar behavior as opposed to the ULR control with the same parameter values. The rightmost column of Fig. 1 shows zonal means and standard deviations across the ensembles. More variables are shown in Figs. S2-S4.

For many fields, including 200 hPa zonal wind (U200), total precipitation (PRECT), and shortwave cloud forcing (SWCF), the ULR model appears capable of reproducing many aspects of large-scale climate patterns, notwithstanding some regional differences. On the other hand, for a few fields, such as total grid-box cloud liquid water path (TGCLDLWP) in the bottom row of Fig. 1, ULR and SR output have larger differences. Zonal-mean patterns in Figs. 1 and S4 often show similarities between resolutions, even where the magnitudes of the ULR and SR output differ (e.g., zonal-mean profiles of PRECT). Further, ensemble-mean mass streamfunction and zonal mean zonal wind profiles show that a clear Hadley circulation exists in ULR output, though somewhat wider and more intense than its SR counterpart (Fig. S5). The similarities in spatial patterns of most variables between resolutions suggest that the ULR configuration provides an adequate representation of the standard resolution climate, particularly considering its value in reducing computational cost.

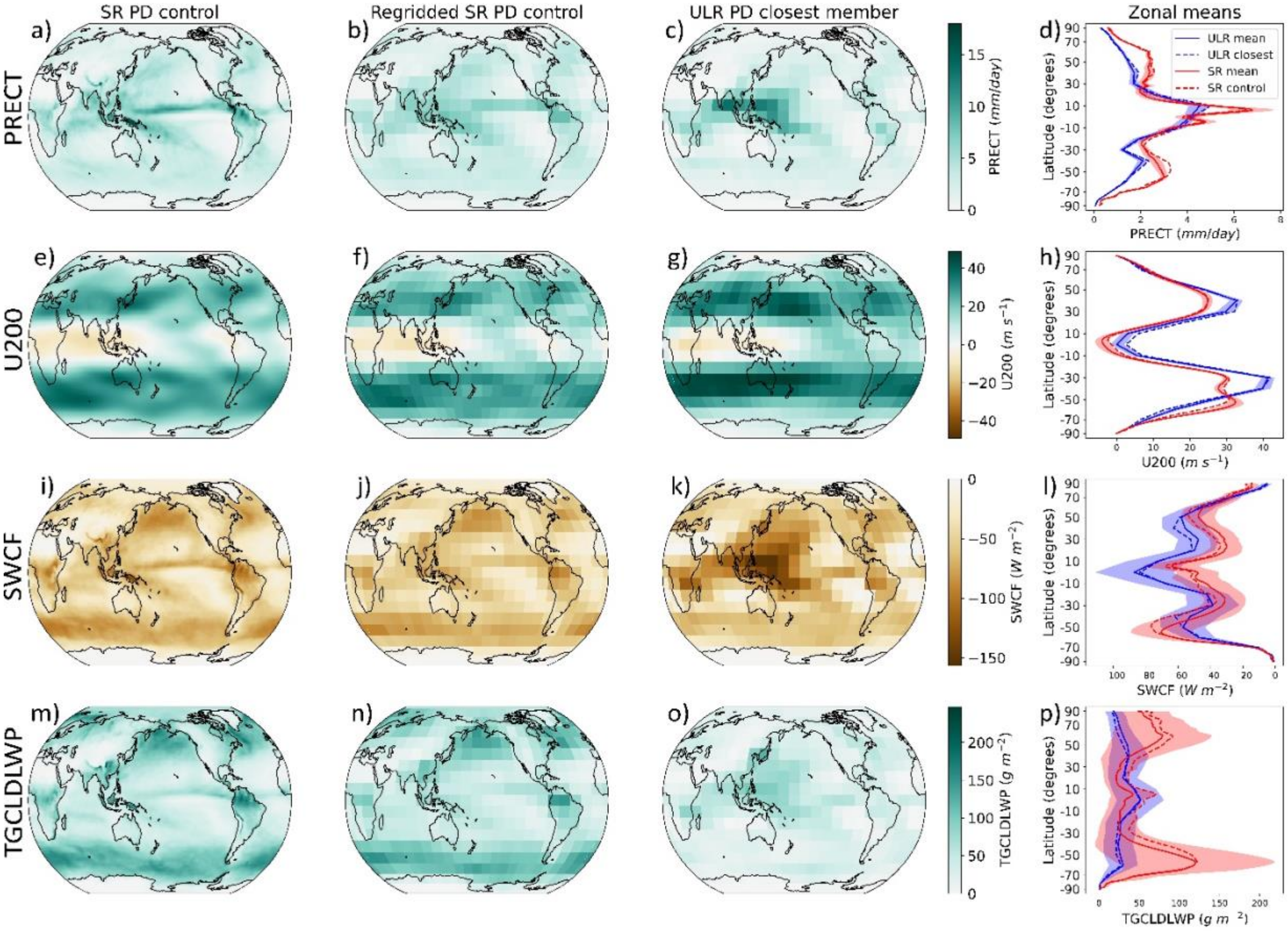

**Figure 1:** Comparison of output between standard-resolution (SR) and ultra-low-resolution (ULR) configurations. Output from (left column) SR PD control, (center-left) SR PD control regridded to ultra-low resolution, and (center-right) overall-closest ULR PD member to SR PD control. Results are shown for PRECT, U200, SWCF, and TGCLDLWP (defined in text). Following Fig. 3 from Eidhammer et al. (2024), right column shows zonal mean profiles of SR (red solid line) and ULR PPE (blue solid line). Shading indicates ±1 ensemble standard deviation, and dashed lines show SR control (red) and closest ULR member (blue) profiles.

### *3.2. Comparing parameter sensitivity between resolutions*

We aim to determine whether the ULR PPE can provide useful information about effects of parameter changes in the SR configuration. Answering this question requires comparing the behavior of the ULR and SR model configurations across parameter space. We quantify the effects of parameter changes on model output by performing multiple linear regression of global means of each of the 20 variables in Table S2 against all 45 perturbed parameters. This methodology differs slightly from the single parameter-variable regression approach of Eidhammer et al. (2024), as we aim to isolate the impact of each parameter on each variable. These twenty regression analyses are run separately for the ULR and SR PPEs. Following Eidhammer et al. (2024), global-mean output data are standardized and parameter values are normalized to the range [0, 1] prior to running regression. The linearity of most parameter-variable relationships (subset shown in Fig. S6) justifies using a linear regression approach.

Fig. 2(a-b) shows coefficients of regression between each parameter and variable for the ULR and SR PPEs, with results for each variable occupying a column. Since standardization and regression are performed individually for each PPE, Figs. 2a-b compare ensemble-relative responses of CAM6.3 to parameter changes. This key measure is unaffected by the differences in variance between ULR and SR PPE output quantified in Fig. S7. Comparing all regression coefficients from Fig. 2a with corresponding coefficients from Fig. 2b, the correlation coefficient is 0.78, which increases to 0.85 when comparing only regression coefficients that are significant at the $p=0.05$ level (black dots in Fig. 2) for either PPE. Thus, patterns of parameter sensitivity between the ULR and SR configurations appear quite similar.

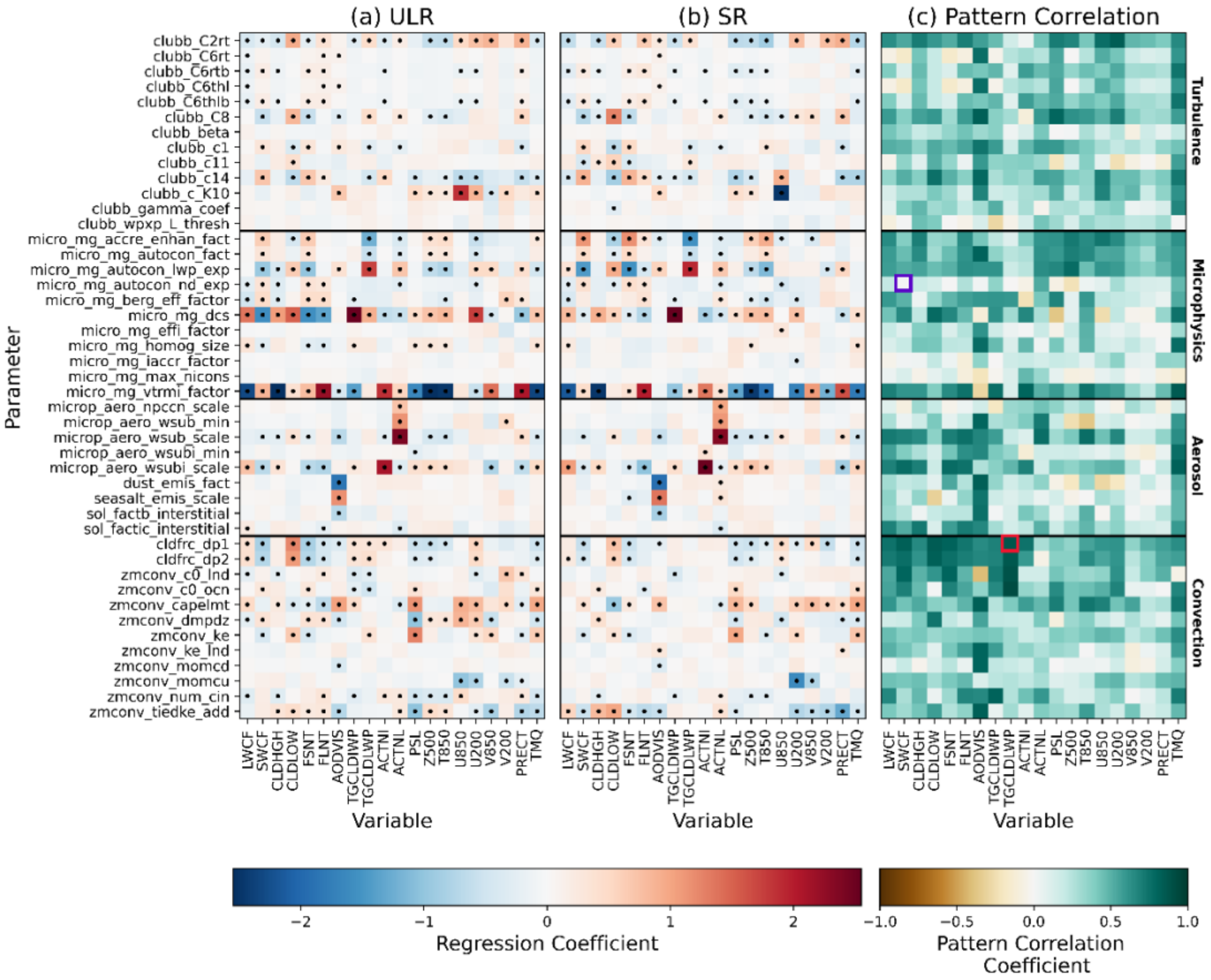

**Figure 2:** Coefficients of multiple linear regression between normalized parameter values and each standardized global mean output variable for present-day runs of the (a) ultra-low-resolution configuration and (b) standard-resolution configuration. Dots indicate significance at $p=0.05$ level using two-tailed t-test. Panel (c) shows spatial pattern correlation coefficients between regression coefficient maps (see text) from the ultra-low-resolution and standard-resolution configurations. Boxed cells in panel (c) correspond to maps in Figure S8.

We next consider whether similarities in global-mean parameter sensitivity between configurations extend to similarities in spatial parameter sensitivity. Hence, we run the regression analyses described above at each model grid cell for both configurations (with SR output conservatively regridded to the ULR grid). We plot regression coefficients on maps (examples in Fig. S8), revealing where variables are most sensitive to parameters, then compute pattern correlation coefficients between these ULR and SR regression coefficient maps (shown in Fig. 2c). Since pattern correlation is most meaningful when strong parameter-variable sensitivity exists, we identify parameter-variable combinations for which, in either PPE, global-mean regression coefficients are significant ($p<0.05$, dots) or grid-cell regression coefficients are significant across more than 50% of Earth’s area ($p<0.05$, squares) in Fig. S9. For just under half (176 of 394) of these higher-sensitivity parameter-variable pairs, pattern correlation coefficients exceed 0.5, with similar and dissimilar spatial parameter sensitivity exemplified in Figs. S8a-b and S8c-d, respectively. Moderate-to-high pattern correlations indicate spatially similar responses to parameter changes between the configurations. Agreement in base state patterns (e.g., cloud fraction) contributing to agreement in patterns of parameter sensitivity (e.g., effects of microphysics parameters) may explain a share of high pattern correlations. Nevertheless, the ULR and SR configurations agree consistently in their global mean response to parameter changes, and a substantial set of variable-parameter pairs show spatially similar parameter sensitivity.

Comparing global-mean output from SR members and corresponding ULR members provides a straightforward way to summarize similarities in parameter sensitivity between the configurations. Fig. 3 shows global-mean output from ULR and SR PPE members for nine variables including cloud and total feedbacks, with results for additional fields in Fig. S10. For all variables except feedbacks and winds, $R^2$ values fall between 0.59 and 0.94, suggesting that both configurations respond similarly to simultaneous perturbation of all 45 parameters. Relationships between ULR and SR feedback components are weaker than relationships between direct model outputs, especially for total feedback (Fig. 3i, $R^2 = 0.2$). However, Duffy et al. (2024) found that parameter perturbation in the SR configuration of CAM6.3 could produce a range of modeled climate sensitivities comparable in magnitude to the CMIP6 range, and the total feedback data in Fig. 3i indicates that this finding still extends to the ULR configuration. For most variables in Figs. 3 and S10, the ULR PPE output spans a larger range than its SR counterpart. Further, biases between the ULR and SR output exist for some fields (e.g., PRECT). The presence of such deviations from a one-to-one relationship is not surprising given the potential impacts of resolution-dependent parameters or differences caused by the resolution change. However, the ULR PPE’s ability to largely reproduce the parameter sensitivity of the SR PPE – even for some feedback components – reinforces the similarities in model behavior seen in Fig. 2.

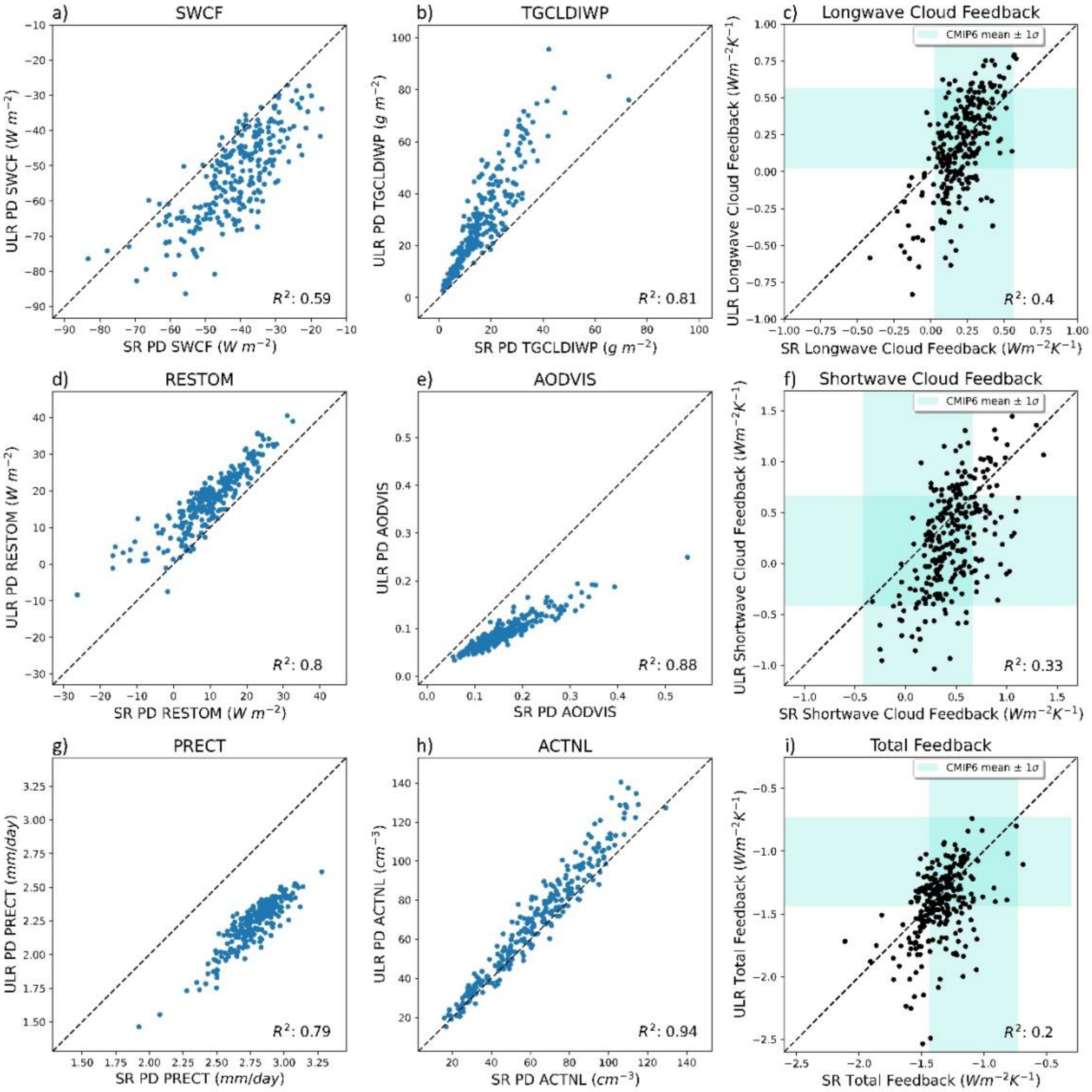

**Figure 3:** Scatterplots comparing global mean output from present-day runs of ultra-low-resolution and standard-resolution PPE members. Left two columns show global mean shortwave cloud forcing (SWCF), total grid box cloud ice water path (TGCLDIWP), top of model net radiative flux (RESTOM), 550nm day-only aerosol optical depth (AODVIS), total precipitation (PRECT), and average cloud top droplet number (ACTNL, normalized by fractional occurrence of cloud top liquid). Rightmost column shows shortwave cloud, longwave cloud, and total feedback comparisons. One-to-one line is dashed. Shading depicts CMIP6 mean ±1 standard deviation, obtained from Zelinka et al. (2020, 2022).

### *3.3. Model output in behavior space*

Using a single summary measure of model behavior can further simplify the comparison among ensemble members by avoiding variable-by-variable analyses. To this end, we represent each ensemble member’s output by a point in a 20-dimensional ‘behavior space’ whose coordinates correspond to global means of the member’s 20 output variables in Table S1, weighted equally and standardized across the ensemble. As in Section 3.2, each ensemble’s output is standardized individually; hence, coordinates in behavior space are ensemble-relative, with both ensemble means centered at the origin.

Distances between ensemble members in behavior space quantitatively measure differences in their global-mean behavior. For a given SR member, we compute the Euclidean distance between its output and the output of the corresponding ULR member with the same parameter set (SR-ULR distance), as well as the distances between its output and all other SR members’ output (SR-SR distances). The SR-ULR distance reflects the impact of the resolution change, while SR-SR distances reflect the impacts of parameter set changes and serve as benchmarks for SR-ULR distances. Fig. 4a depicts SR-ULR distances as percentiles of SR-SR distances for each member. Most members (242 of 262) have distance percentiles below 20, indicating that the ULR member is closer to the SR member than 80 percent of other SR runs. Hence, the change from standard resolution to ultra-low resolution generally impacts model behavior much less than changing the parameter set.

To better visualize ensemble members in behavior space, we reduce the behavior space dimensionality by running PCA on the standardized 20-dimensional global-mean output data from both resolutions combined. Fig. 4b uses the first three principal components, which explain 65% of the variance in global-mean output, as axes of a low-dimensional behavior space. Fig. 4c highlights 14 SR-ULR pairs with varying distance percentiles (stars in Fig. 4a) within this space. The distances between corresponding SR and ULR members (black lines) are mostly small compared to the size of the cloud of SR members. This visually reflects the nonuniform distribution of distance percentiles in Fig. 4a and the similarity between ULR and SR model behavior.

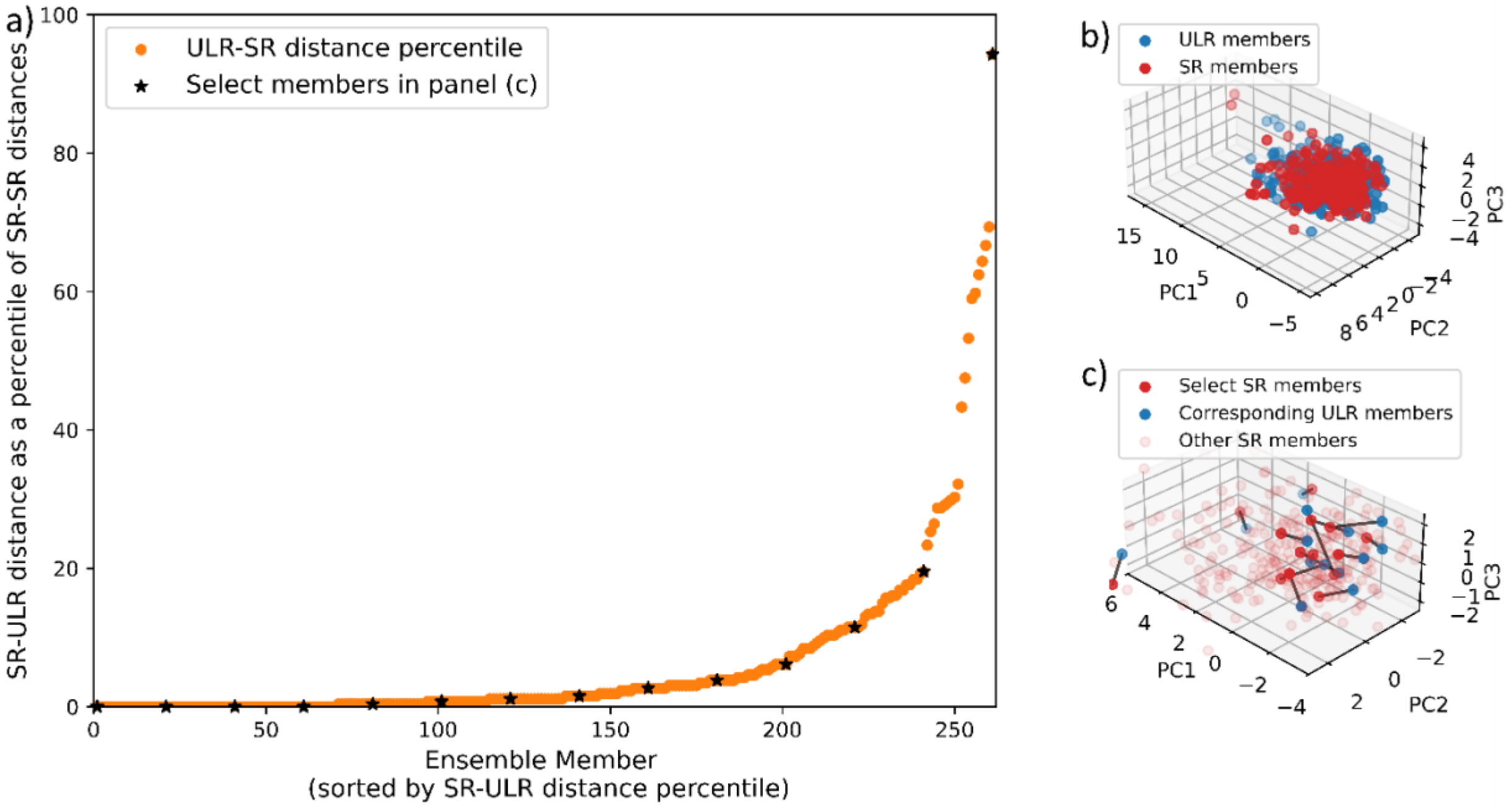

**Figure 4:** Analyses of PPE output in behavior space. Panel (a) shows distance between each member’s present-day standard-resolution and ultra-low-resolution runs (SR-ULR distance) as a percentile of distances between its standard-resolution run and all other members’ standard-resolution runs (SR-SR distance). Global-mean output from each ensemble is individually standardized prior to computation. Black stars highlight members shown in panel (c). Panel (b) shows output from all ensemble members in a reduced principal component space. In this same space (with different axis limits), panel (c) highlights fourteen standard-resolution members (dark red points) and their distances (black lines) to corresponding ultra-low-resolution members (blue points). Light red points denote other standard resolution members.

## 4. Discussion

In summary, we run the existing CAM6.3 PPE (Eidhammer et al., 2024) at ultra-low-resolution (ULR) and find that it shares similar parameter sensitivity to the standard-resolution (SR) configuration. Given these behavioral similarities between resolutions, two potential avenues for using computationally inexpensive ULR runs arise. First, ULR runs could help predict SR model behavior, which may be valuable in parameter constraint or tuning efforts, or even in defining parameter ranges for future PPEs. The utility of this approach depends on two topics left for future work: (i) its effectiveness relative to emulator-based predictions of SR model output and (ii) whether predictability extends to spatial patterns or only summary measures. Second, future work could directly use ULR runs to sample orders of magnitude more parameter values within PPEs, permitting exploration of nonlinear parameter interactions or of model behavior across large parameter ranges. This direct approach offers a potential advantage over emulation, as output is obtained by integration of model equations instead of statistical predictions.

The similarities in ULR and SR model behavior indicate that very-low-resolution model runs still contain substantial amounts of information about their standard-resolution counterparts. These findings align with prior work leveraging low-resolution model runs in emulator frameworks. Anderson and Lucas (2018) find that random forests trained on lower-resolution (2 and 4-degree) runs can predict standard-resolution (1-degree) global-mean top-of-atmosphere radiative flux for unseen parameter combinations. Further, Fletcher et al. (2022) show some success in predicting spatial patterns of standard-resolution variables using a convolutional neural network, even when using only lower-resolution runs for training. While these studies ultimately employ emulators, our findings reinforce their conclusions regarding the information content in low-resolution runs.

Our work contends with the common challenge of characterizing climate model behavior using a selection of output variables. While we attempt to analyze a representative set of single-level variables, interconnected processes inevitably cause covariance between fields. Indeed, the three leading principal components capture 65% of global-mean output variance across the PPEs. Further, different a priori expectations regarding parameter sensitivity apply to different parameter-variable pairs. For example, the dust emission factor (*dust_emis_fact*) parameter and aerosol optical depth (AODVIS) variable have a clear physical connection which likely drives the similarity in *dust_emis_fact*-AODVIS relationships between resolutions (Figs. 2a, 2b). The use of prescribed dust emissions also likely enhances the spatial similarity of *dust_emis_fact*-AODVIS relationships between the ensembles (Fig. 2c). These connections are less clear for other parameters and variables, so the context of each parameter-variable relationship should be considered when interpreting parameter sensitivity measures in detail.

From an interdisciplinary perspective, climate models are a subset of physics-based models used across disciplines. Efficiently exploring the parameter space of climate models could allow for comparisons between the behavior of climate models and other scientific models. One property of model behavior appearing in models of dynamical systems from biology, physics, and engineering has been coined ‘sloppiness’ (Machta et al., 2013; Quinn et al., 2022; Gutenkust et al., 2007). Sloppiness exists when model behavior varies substantially along a few directions in parameter space, representing important parameter combinations, and remains nearly invariant across many relatively unimportant directions (Gutenkunst et al., 2007; Machta et al., 2013; Quinn et al., 2022). Sloppiness could possibly be leveraged for model simplification in numerical models (Transtrum & Qiu, 2014), but diagnosing sloppiness in climate models would require a very large number of simulations to quantify parameter sensitivity. The ULR model appears valuable for exploring sloppiness, as (i) direct ULR runs are a cost-effective means to characterize parameter sensitivities and (ii) ULR sloppiness findings would likely extend to the SR model given similarities in model behavior.

## 5. Conclusions

We compare the behavior of a low-cost, ultra-low resolution (ULR, 10°×15°) and much higher-cost, standard resolution (SR, 0.9°×1.25°) configuration of CAM6.3 using a PPE from Eidhammer et al. (2024). After verifying that that the ULR configuration can capture many of the fundamentals of the atmosphere’s behavior, we find that the SR and ULR versions of CAM6.3 respond in similar ways to parameter changes, especially in the global-mean sense. Relative to the range of behavior across all PPE members, the global-mean behavior of ULR ensemble members often remains close to the global-mean behavior of their SR counterparts. Thus, exploring the parameter space of climate models using large numbers of ultra-low-resolution runs appears feasible.

Further work is required to quantify the advantages and limitations of running low-cost ULR runs as opposed to traditional emulator-based methods for understanding parameter sensitivity. Additionally, comparison of the resolution-reduction approach to lowering computational cost against other approaches such as short-duration runs (e.g., Qian et al., 2018; Sexton et al., 2019), or even combining the two approaches, remains an area for future research. However, our results suggest that ultra-low-resolution model runs could provide low-cost insights into model parameter sensitivity with potential applications in tuning, investigating effects of parameter interactions, and characterizing model sloppiness.

## Acknowledgments

We thank Ben Sanderson for helpful discussion about the ULR version of CESM. The authors declare there are no conflicts of interest for this manuscript. T.E. was supported by the National Aeronautics and Space Administration grant no. 80NSSC21K1499. I.G. was supported by an Eric and Wendy Schmidt AI in Science Postdoctoral Fellowship. This material is based upon work supported by the NSF National Center for Atmospheric Research, which is a major facility sponsored by the U.S. National Science Foundation under Cooperative Agreement No. 1852977.

## Open Research

Standard-resolution CAM6.3 PPE model output was obtained from T. Eidhammer via personal communication, but these data are also available online at https://doi.org/10.26024/BZNE-YF09 (Eidhammer et al., 2022). Feedbacks were calculated via radiative feedback kernels developed by Pendergrass (2018, 2019), available at https://doi.org/10.5281/zenodo.997899. CMIP6 data were obtained from Zelinka et al. (2020, 2022) and are accessible at https://doi.org/10.5281/zenodo.6647291. Time-averaged CAM6.3 output from standard-resolution and ultra-low-resolution runs, along with all code used in this work, is available via Zenodo at https://doi.org/10.5281/zenodo.15659544.

Supporting Information for

# Parameter Sensitivity of an Ultra-Low-Resolution Climate Model

**B. Moose[1,2], I. Griniasty[3,4], A. G. Pendergrass[1], T. Eidhammer[5], M. L. Duffy[6,7]**

[1]Department of Earth and Atmospheric Sciences, Cornell University, Ithaca, NY, USA

[2]School of Meteorology, University of Oklahoma, Norman, OK, USA

[3]School of Mechanical Engineering, Tel Aviv University, Tel Aviv, Israel

[4]Center for Physics and Chemistry of Living Systems, Tel Aviv University, Tel Aviv, Israel

[5]NSF National Center for Atmospheric Research, Boulder, CO, USA

[6]Department of Atmospheric Sciences, University of Utah, Salt Lake City, UT, USA

[7]Department of Land, Air, and Water Resources, University of California, Davis, CA, USA

Corresponding author: Angeline G. Pendergrass (a.pendergrass@cornell.edu)

## Contents of this file

Figures S1 to S10
Tables S1 to S2

## Introduction

This document includes supplementary figures, some of which extend figures presented in the associated work for additional model output variables. Tables listing the parameters perturbed in the CAM6.3 PPE and all model output variables considered in the associated paper are also included.

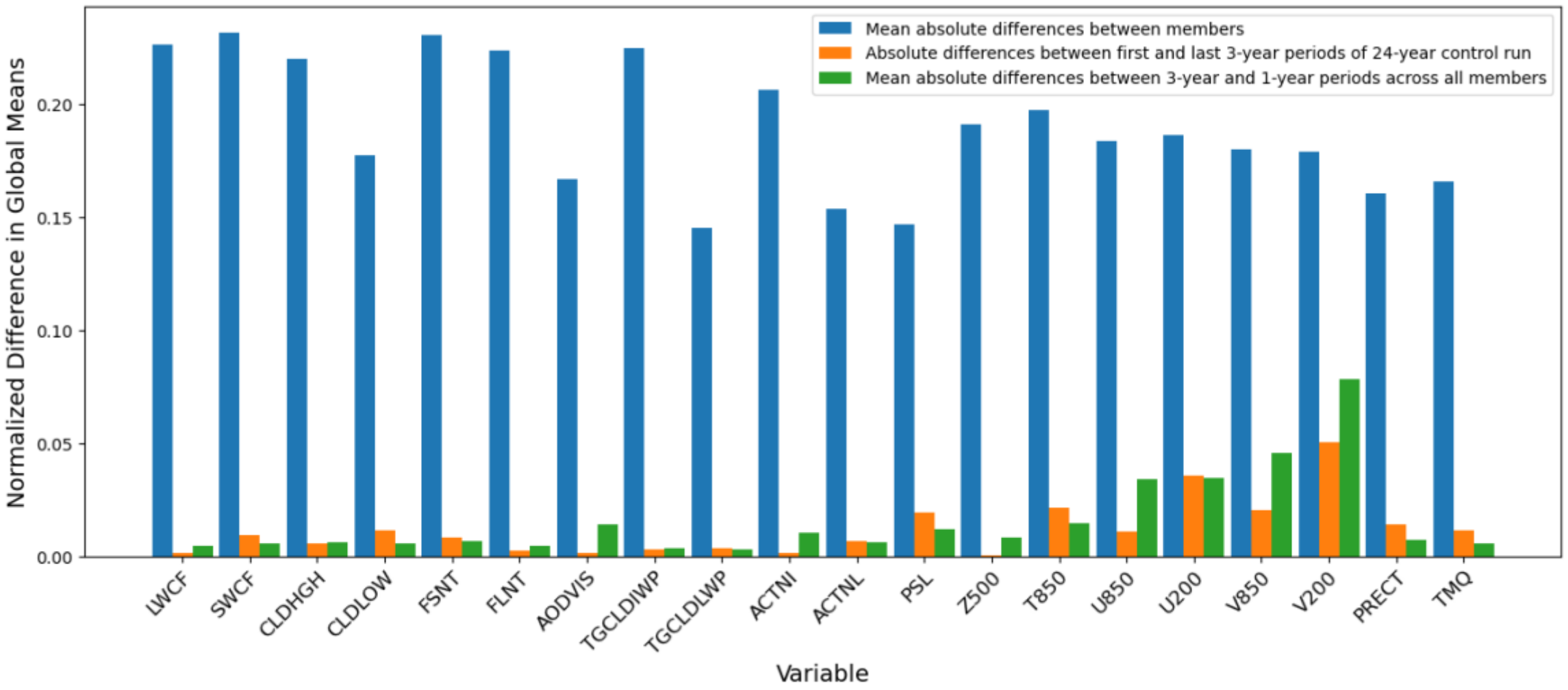

**Figure S1.** Sensitivity of CAM6.3 PD PPE output to run duration and parameter changes. Blue bars indicate average normalized difference in global mean output between PPE members (calculated from temporal means of the three-year runs). Orange bars indicate normalized difference in global mean output between the first and last 3-year periods of a single 24-year run with default parameters. Green bars indicate average normalized difference in global mean output between the first year and all three years of PPE members’ output. Normalization is relative to the minimum and maximum global mean output values among the temporally-averaged three-year PPE runs.

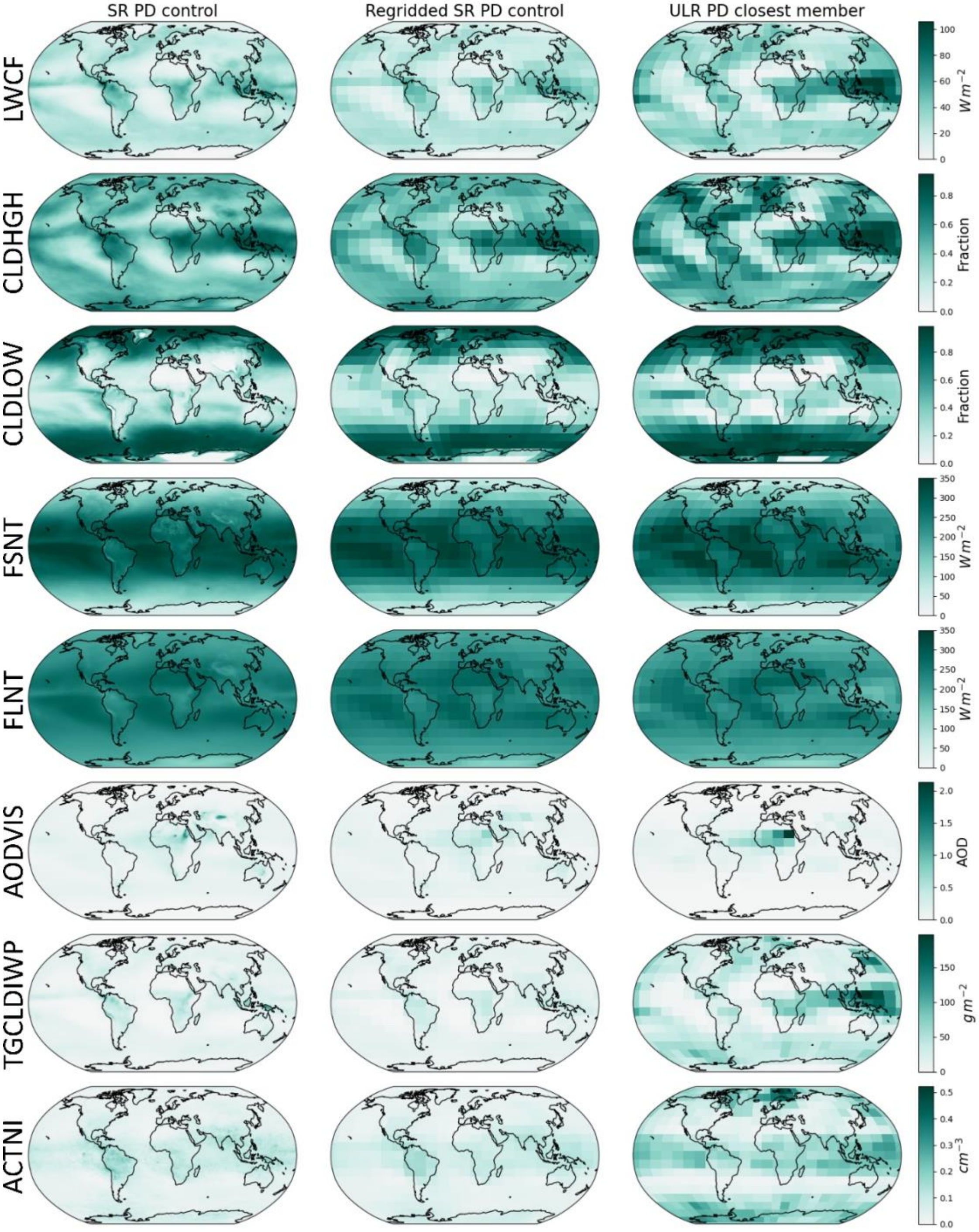

**Figure S2.** Following left columns of Fig. 1 for eight additional variables: longwave cloud forcing (LWCF), vertically-integrated high and low cloud fraction (CLDHGH, CLDLOW), top-of-model net shortwave and longwave flux (FSNT, FLNT), day-only 550 nm aerosol optical depth (AODVIS), total grid-box cloud ice water path (TGCLDIWP), and average cloud top ice number divided by fractional occurrence of cloud top ice (ACTNI).

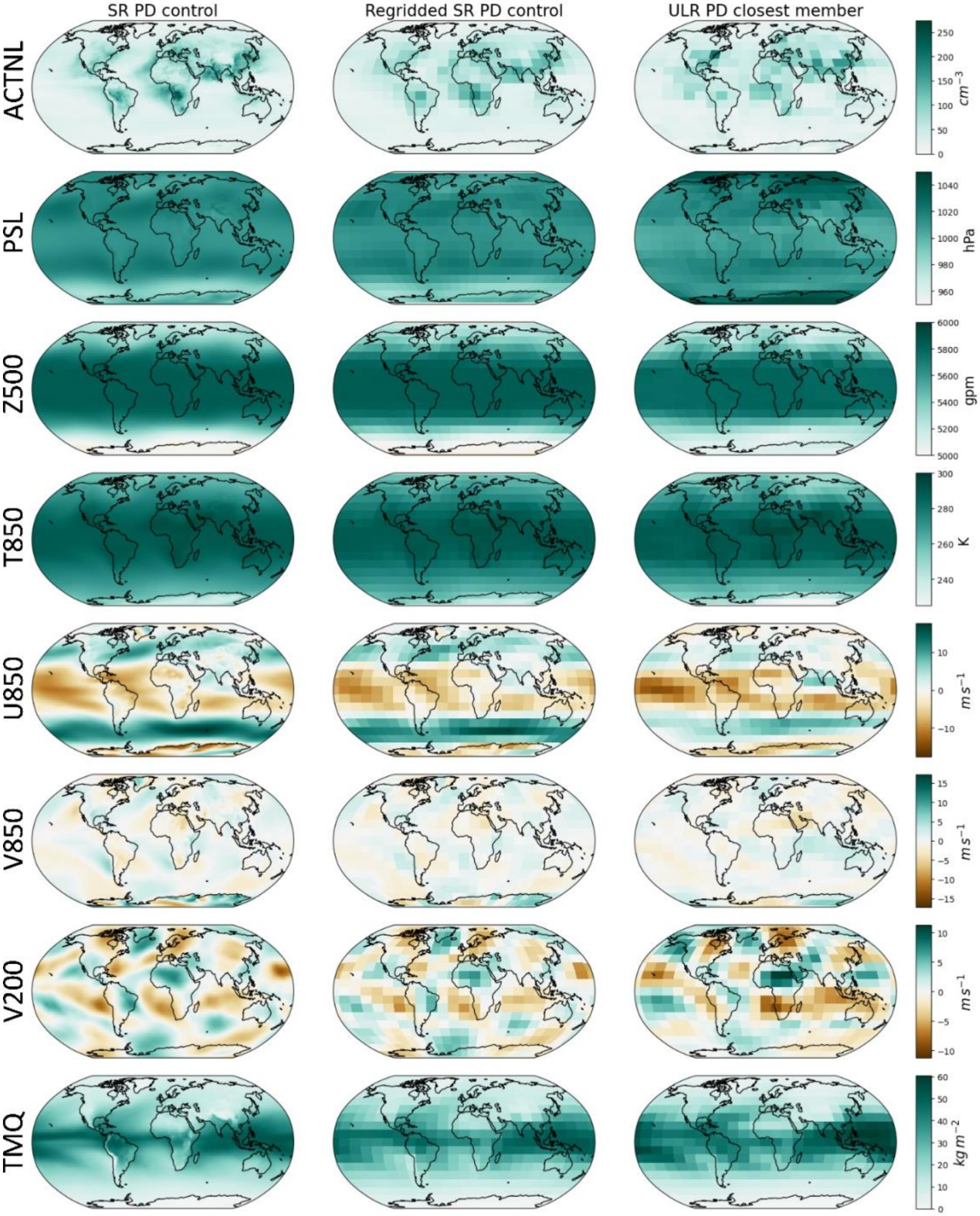

**Figure S3.** Following left columns of Fig. 1 for eight additional variables: average cloud top droplet number divided by fractional occurrence of cloud top liquid (ACTNL), sea level pressure (PSL), 500hPa geopotential height (Z500), 850hPa temperature (T850), 850hPa zonal and meridional winds (U850, V850), 200hPa meridional winds (V200), and total vertically-integrated precipitable water (TMQ).

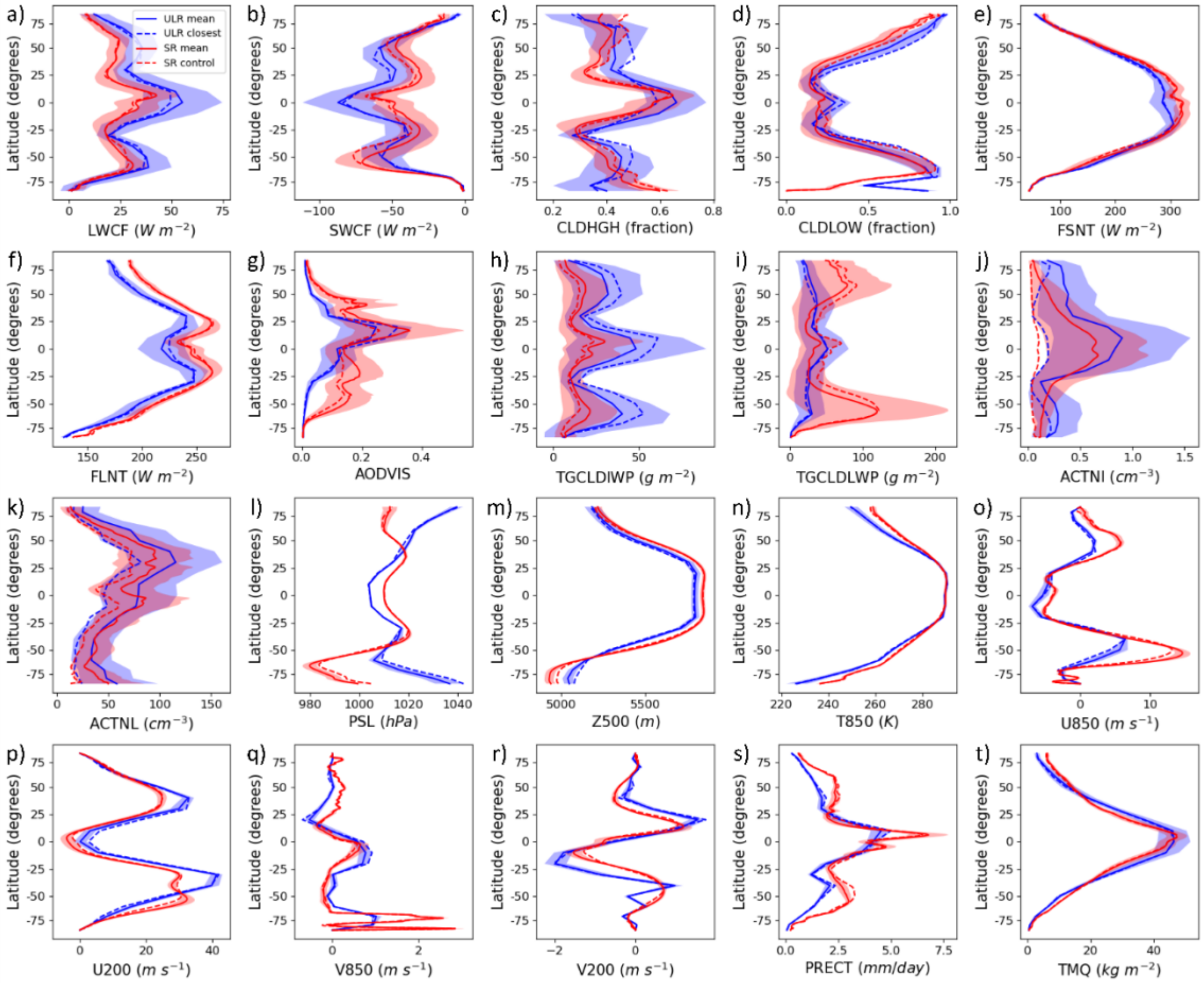

**Figure S4.** Following Fig. 1, right column for the 20 output variables in Table S2.

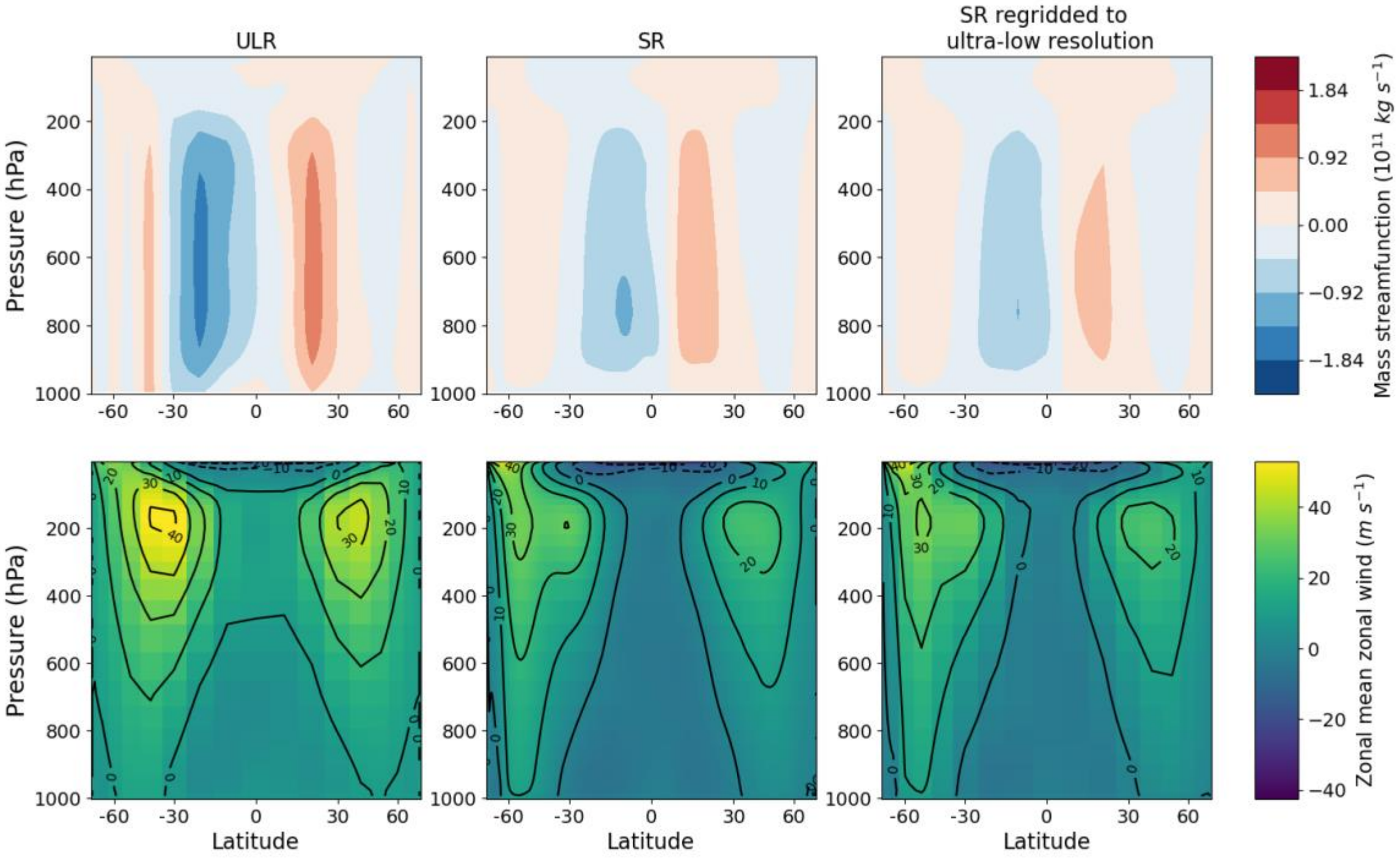

**Figure S5.** PPE-mean mass streamfunction (top row) and PPE-mean zonal mean zonal wind (bottom row) for ultra-low-resolution PPE (left column), standard-resolution PPE (center column), and standard-resolution PPE regridded to ultra-low resolution (right column). All data from present-day scenario PPE runs. Contours and shading in bottom row both show zonal mean zonal wind field.

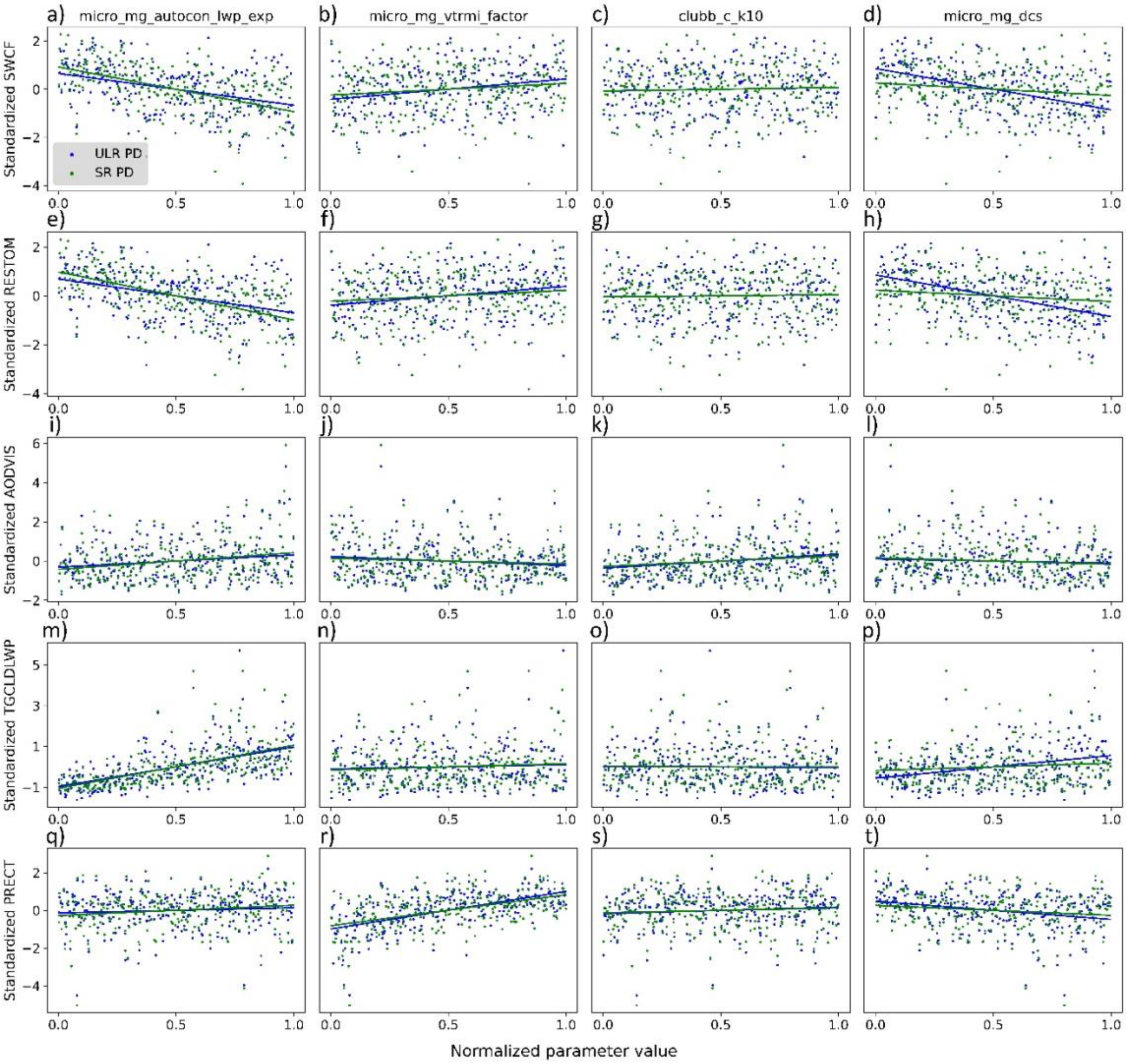

**Figure S6.** Scatterplots of normalized parameter values (horizontal axis) against standardized output variables (vertical axis) for 4 parameters and 5 output variables. Output variable data are standardized individually for the standard-resolution and ultra-low-resolution PPEs. Blue points represent ultra-low-resolution PPE output, green points represent standard-resolution PPE output, and corresponding best-fit lines are shown. Data is from present-day scenario runs.

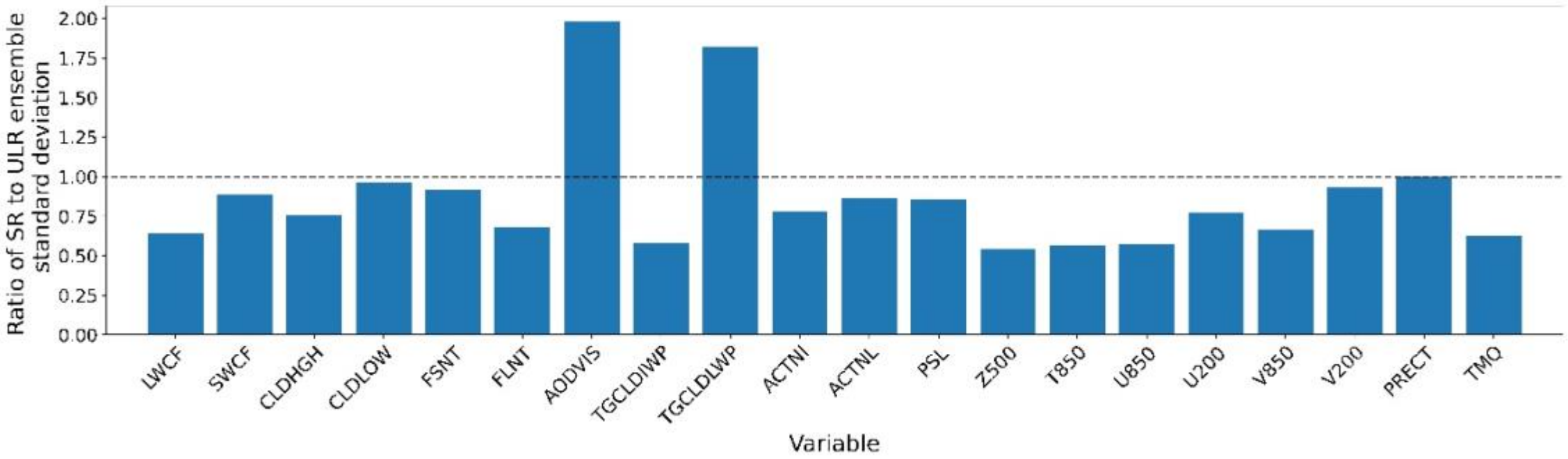

**Figure S7.** Ratio of the ensemble standard deviation of global-mean outputs between the standard-resolution and ultra-low-resolution PPEs for the 20 variables in Table S2. Data is from present-day scenario runs. The dashed black line indicates a ratio of 1. Ratios above (below) 1 indicate that the standard deviation of output across the standard-resolution ensemble exceeds (is lower than) the standard deviation of output across the ultra-low-resolution ensemble.

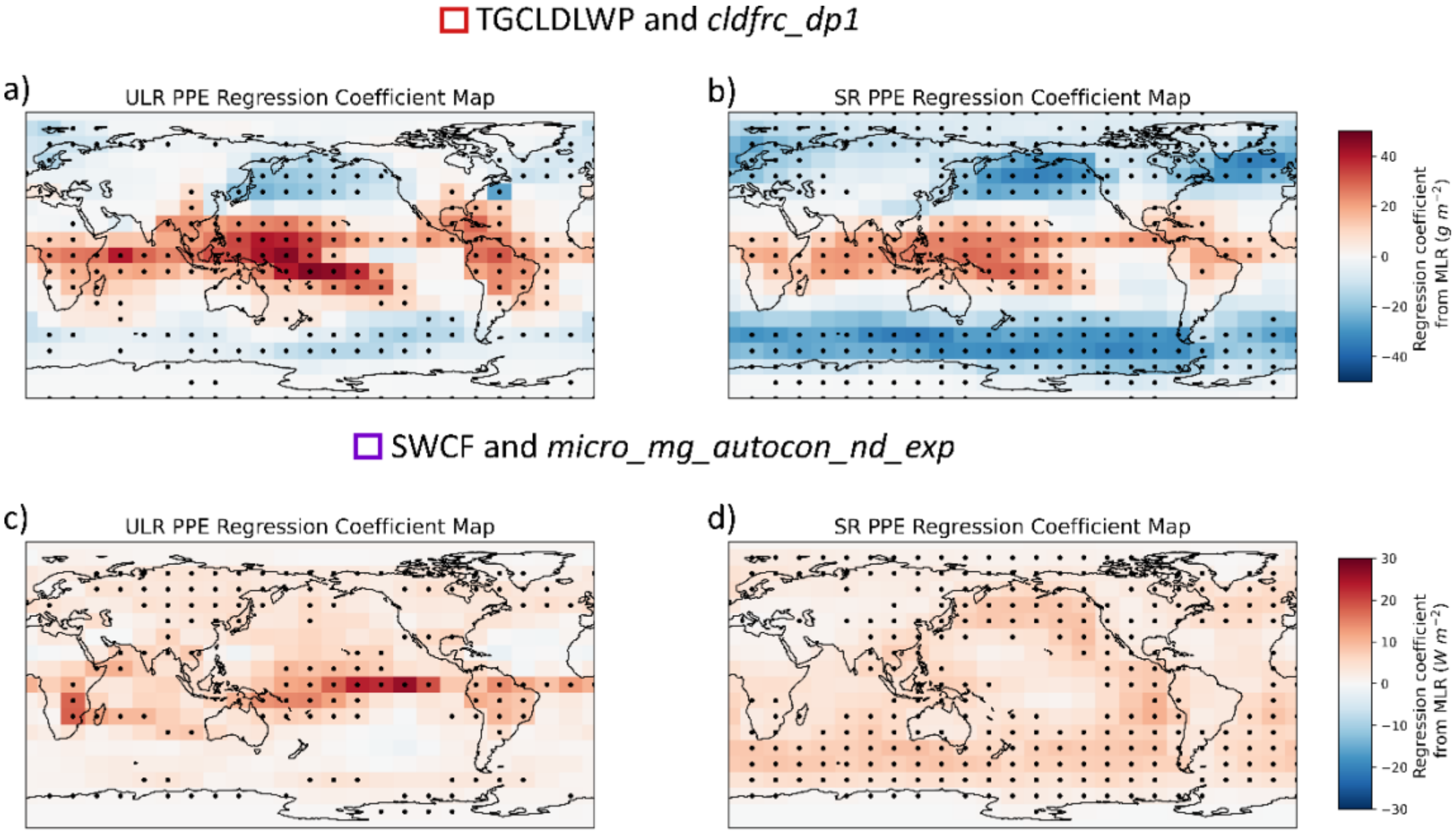

**Figure S8.** Examples of ultra-low-resolution (left column) and standard-resolution (right column) regression coefficient maps for two parameter-variable pairs: TGCLDLWP and *cldfrc_dp1* (top row) and SWCF and *micro_mg_autocon_nd_exp* (bottom row). Regression coefficients are from multiple linear regression (MLR) analysis as described in the text. Shading indicates regression coefficient between unstandardized output variable and normalized parameter value at each grid cell, with standard-resolution data regridded to ultra-low-resolution grid prior to computation of regression coefficients. Stippling indicates regression coefficient significance at $p=0.05$ level (two-tailed t-test) computed for individual grid cells. Colored boxes in panel titles correspond to highlighted cells in Figure 2c such that the pattern correlation between the ultra-low-resolution and standard-resolution maps in this figure is boxed with the corresponding color in Figure 2c.

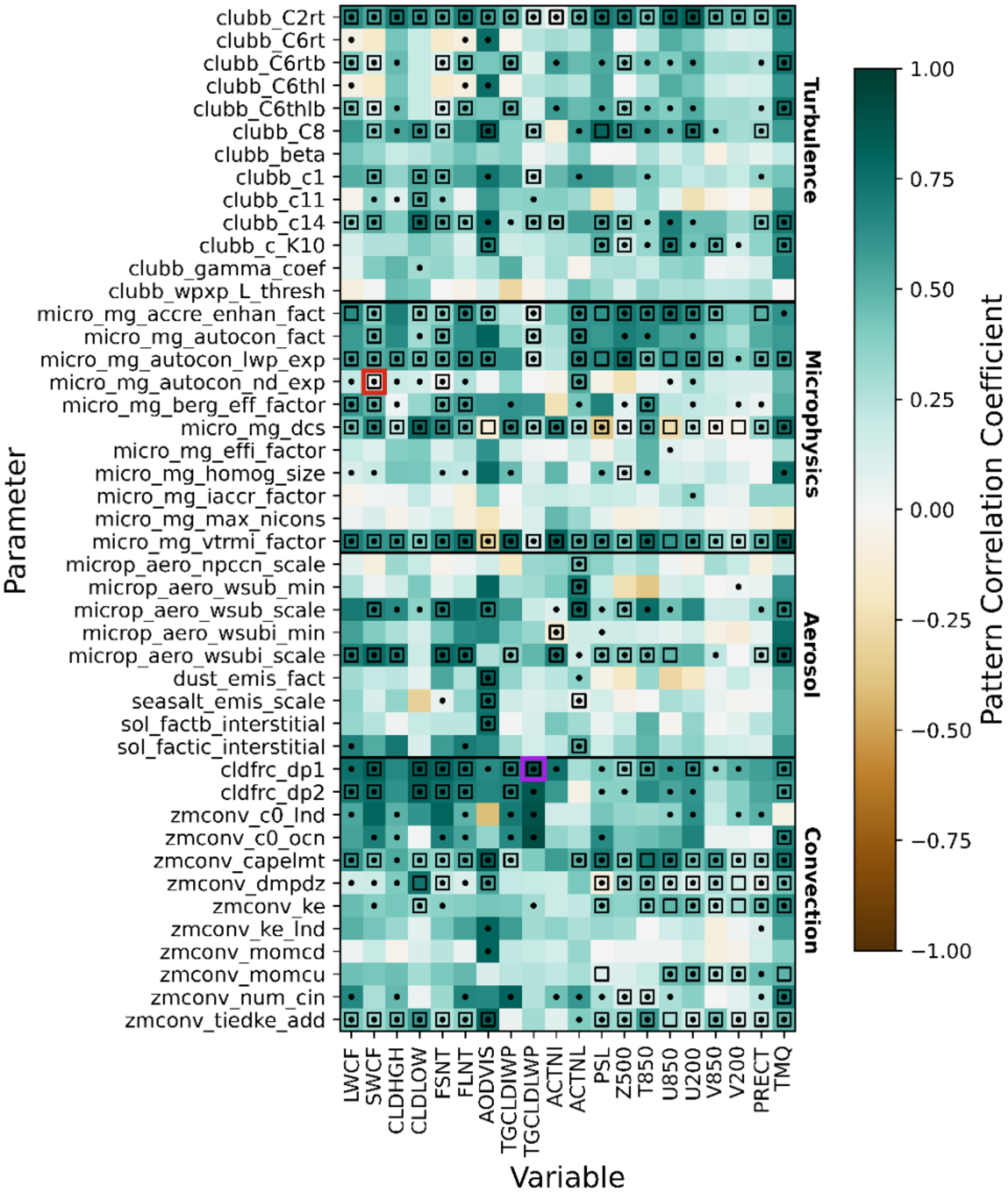

**Figure S9.** As in Fig. 2c, but with measures of global-mean and spatial significance of parameter-variable relationships overlaid. Dots denote parameter-variable pairs with significant global-mean regression coefficients at $p=0.05$ level in either PPE (two-tailed t-test). Regression coefficients are from the multiple linear regression analysis as described in the text. Squares denote pairs with significant regression coefficients at the $p=0.05$ level (two-tailed t-test) for greater than 50% of Earth’s area in either PPE.

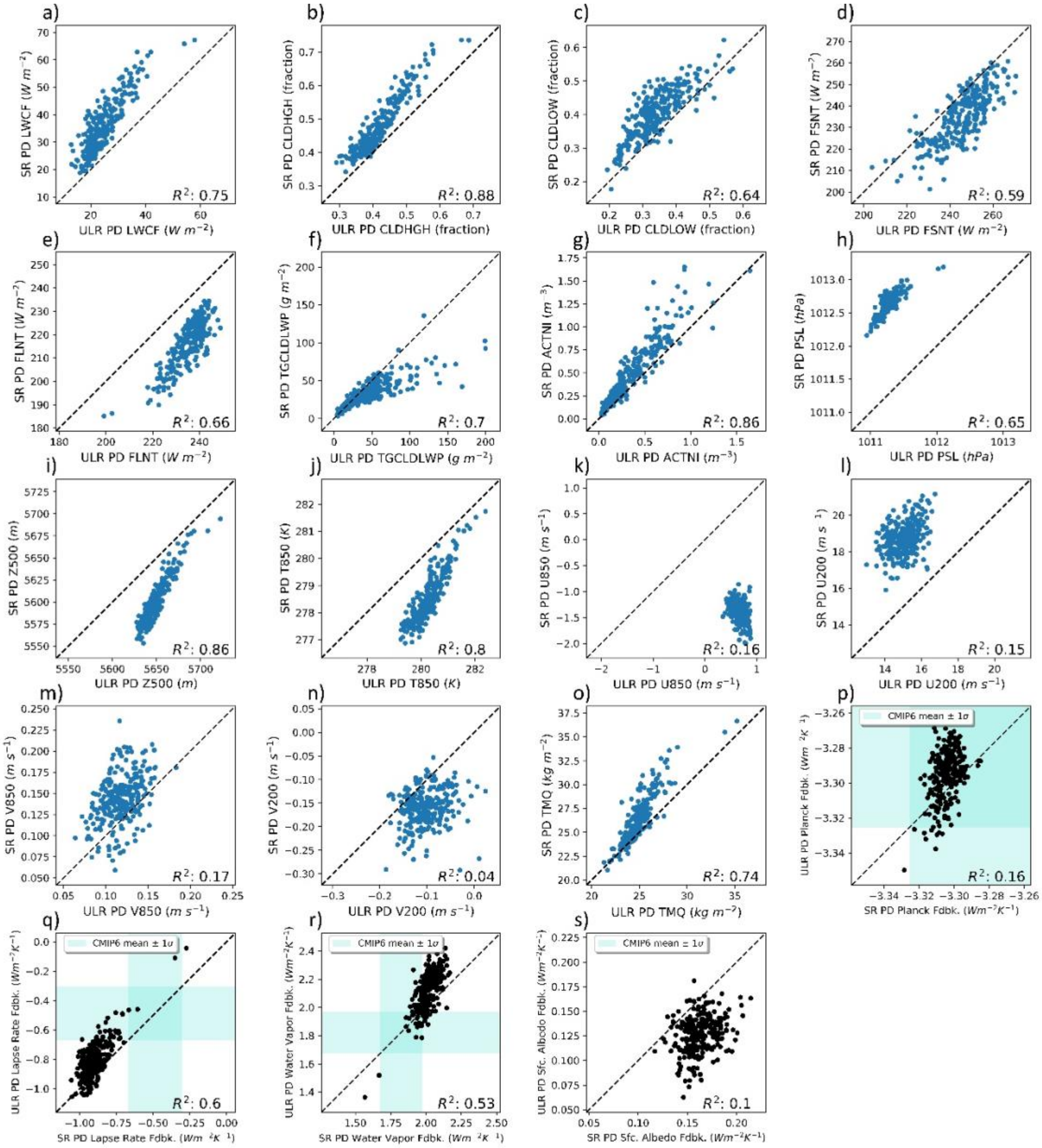

**Figure S10.** First 15 panels extend the left two columns of Fig. 3 for all additional variables, and last 4 panels extend the right column of Fig. 3 for additional feedback components. CMIP6 shading is not shown on surface albedo feedback subplot since it is outside axis ranges.

**Table S1**
Information about perturbed parameters in the CAM6.3 PPE

| Physics scheme | Parameter name | Description | Default | Min | Max |
| --- | --- | --- | --- | --- | --- |
| CLUBB | clubb_C2rt | Damping on scalar variances | 1 | 0.2 | 2 |
| | clubb_C6rt | Low skewness in C6rt skewness function | 4 | 2 | 6 |
| | clubb_C6rtb | High skewness in C6rt skewness function | 6 | 2 | 8 |
| | clubb_C6thl | Low skewness in C6thl skewness function | 4 | 2 | 6 |
| | clubb_C6thlb | High skewness in C6thl skewness function | 6 | 2 | 8 |
| | clubb_C8 | Coef. no. 1 in C8 skewness equation | 4.2 | 1 | 5 |
| | clubb_beta | Set plume widths for theta_l and rt | 2.4 | 1.6 | 2.5 |
| | clubb_c1 | Low Skewness in C1 skewness | 1 | 0.4 | 3 |
| | clubb_c11 | Low Skewness in C11 skewness | 0.7 | 0.2 | 0.8 |
| | clubb_c14 | Constant for $u'^2$ and $v'^2$ terms | 2.2 | 0.4 | 3 |
| | clubb_c_K10 | Momentum coefficient of Kh_zm | 0.5 | 0.2 | 1.2 |
| | clubb_gamma_coef | Low skewness: gamma coef. skewness | 0.308 | 0.25 | 0.35 |
| | clubb_wpxp_L_thresh | Length-scale threshold below which extra damping is applied to C6 and C7 | 60 | 20 | 200 |
| MG2 | micro_mg_accre_enhan_fact | Accretion enhancing factor | 1 | 0.1 | 10 |
| | micro_mg_autocon_fact | Autoconversion factor | 0.01 | 0.005 | 0.2 |
| | micro_mg_autocon_lwp_exp | LWP exponent | 2.47 | 2.1 | 3.3 |
| | micro_mg_autocon_nd_exp | Autoconversion exponent | −1.1 | −0.8 | −2 |
| | micro_mg_berg_eff_factor | Bergeron efficiency factor | 1 | 0.1 | 1 |
| | micro_mg_dcs | Autoconversion size threshold ice–snow | $5 \times 10^{-4}$ | $5 \times 10^{-5}$ | $1 \times 10^{-3}$ |
| | micro_mg_effi_factor | Scale effective radius for optics calculation | 1 | 0.1 | 2 |
| | micro_mg_homog_size | Homogeneous freezing ice particle size | $2.5 \times 10^{-5}$ | $1 \times 10^{-5}$ | $2 \times 10^{-4}$ |
| | micro_mg_iaccr_factor | Scaling ice and snow accretion | 1 | 0.2 | 1 |
| | micro_mg_max_nicons | Maximum allowed ice number concentration | $1 \times 10^{8}$ | $1 \times 10^{5}$ | $1 \times 10^{-2}$ |
| | micro_mg_vtrmi_factor | Ice fall speed scaling | 1 | 0.2 | 5 |
| Aerosol | microp_aero_npccn_scale | Scale activated liquid number | 1 | 0.33 | 3 |
| | microp_aero_wsub_min | Min subgrid velocity for liquid activation | 0.2 | 0 | 0.5 |
| | microp_aero_wsub_scale | Subgrid velocity for liquid activation scaling | 1 | 0.1 | 5 |
| | microp_aero_wsubi_min | Min subgrid velocity for ice activation | 0.001 | 0 | 0.2 |
| | microp_aero_wsubi_scale | Subgrid velocity for ice activation scaling | 1 | 0.1 | 5 |
| | dust_emis_fact | Dust emission scaling factor | 0.7 | 0.1 | 1 |
| | seasalt_emis_scale | Sea salt emission scaling factor | 1 | 0.5 | 2.5 |
| | sol_factb_interstitial | Below-cloud scavenging of interstitial modal aerosols | 0.1 | 0.1 | 1 |
| | sol_factic_interstitial | In-cloud scavenging of interstitial modal aerosols | 0.4 | 0.1 | 1 |
| ZM | cldfrc_dp1 | Parameter for deep convection cloud fraction | 0.1 | 0.05 | 0.25 |
| | cldfrc_dp2 | Parameter for deep convection cloud fraction | 500 | 100 | 1000 |
| | zmconv_c0_lnd | Convective autoconversion over land | 0.0075 | 0.002 | 0.1 |
| | zmconv_c0_ocn | Convective autoconversion over ocean | 0.03 | 0.02 | 0.1 |
| | zmconv_capelmt | Triggering threshold for ZM convection | 70 | 35 | 350 |
| | zmconv_dmpdz | Entrainment parameter | $-1 \times 10^{-3}$ | $-2 \times 10^{-3}$ | $-2 \times 10^{-4}$ |
| | zmconv_ke | Convective evaporation efficiency | $5 \times 10^{-6}$ | $1 \times 10^{-6}$ | $1 \times 10^{-5}$ |
| | zmconv_ke_lnd | Convective evaporation efficiency over land | $1 \times 10^{-5}$ | $1 \times 10^{-6}$ | $1 \times 10^{-5}$ |
| | zmconv_momcd | Efficiency of pressure term in ZM downdraft CMT | 0.7 | 0 | 1 |
| | mconv_momcu | Efficiency of pressure term in ZM updraft CMT | 0.7 | 0 | 1 |
| | zmconv_num_cin | Allowed number of negative buoyancy crossings | 1 | 1 | 5 |
| | zmconv_tiedke_add | Convective parcel temperature perturbation | 0.5 | 0 | 2 |

**Table S1.** List of parameters perturbed within CAM6.3 PPE along with parameter descriptions, default values, and expert-elicited minimum and maximum bounds. From Eidhammer et al. (2024). CLUBB, MG2, and ZM are the turbulence, microphysics, and aerosol parameterization schemes used in CAM6.3.

| **Table S2**<br>Description of variables used in analysis | |
| --- | --- |
| **Variable shortname** | **Variable description** |
| LWCF | Longwave cloud forcing $(\mathbf{W\ m^{-2}})$ |
| SWCF | Shortwave cloud forcing $(\mathbf{W\ m^{-2}})$ |
| CLDHGH | Vertically-integrated high cloud (Fraction) |
| CLDLOW | Vertically-integrated low cloud (Fraction) |
| FSNT | Net solar flux at top of model, positive-down $(\mathbf{W\ m^{-2}})$ |
| FLNT | Net longwave flux at top of model, positive-up $(\mathbf{W\ m^{-2}})$ |
| AODVIS | Aerosol optical depth at 550nm (day only, unitless) |
| TGCLDIWP | Total grid-box cloud ice water path $(\mathbf{g\ m^{-2}})$ |
| TGCLDLWP | Total grid-box cloud liquid water path ($\mathbf{g\ m^{-2}}$) |
| ACTNI | Average cloud top ice number concentration divided by fractional occurrence of cloud top liquid ($\mathbf{cm^{-3}}$) |
| ACTNL | Average cloud top droplet number concentration divided by fractional occurrence of cloud top liquid ($\mathbf{cm^{-3}}$) |
| PSL | Sea level pressure (hPa) |
| Z500 | 500hPa geopotential height (gpm) |
| T850 | 850hPa temperature (K) |
| U850 | 850hPa zonal wind ($\mathbf{m\ s^{-1}}$) |
| U200 | 200hPa zonal wind ($\mathbf{m\ s^{-1}}$) |
| V850 | 850hPa meridional wind ($\mathbf{m\ s^{-1}}$) |
| V200 | 200hPa meridional wind ($\mathbf{m\ s^{-1}}$) |
| PRECT | Total precipitation rate ($\mathbf{mm\ day^{-1}}$) |
| TMQ | Total vertically integrated precipitable water ($\mathbf{kg\ m^{-2}}$) |

**Table S2.** List of model output variables used in analysis. Second column lists long variable names or descriptions from the CESM output variable catalog along with units used.